\documentclass[]{aastex631}

\shorttitle{NLTE inversions of the Mg\,\textsc{I} 12.32 $\mathrm{\mu}$m line in the sunspot penumbra}
\shortauthors{Wu et al.}

\graphicspath{{./}{figures/}}

\def \kms {{\rm km\;s$^{-1}$}}

\newcommand{\wyc}[1]{{#1}}

\begin{document}

\title{Non-local thermodynamic equilibrium inversions of the Mg\,\textsc{I} 12.32 $\mathrm{\mu}$m line in the sunspot penumbra}

\author{Yuchuan Wu}
\affiliation{State Key Laboratory of Solar Activity and Space Weather, National Astronomical Observatories, Chinese Academy of Sciences, Beijing, China}
\affiliation{School of Astronomy and Space Science, University of Chinese Academy of Sciences, Beijing, China}

\author{Wenxian Li}
\affiliation{State Key Laboratory of Solar Activity and Space Weather, National Astronomical Observatories, Chinese Academy of Sciences, Beijing, China}
\affiliation{School of Astronomy and Space Science, University of Chinese Academy of Sciences, Beijing, China}

\author{Xianyong Bai}
\affiliation{State Key Laboratory of Solar Activity and Space Weather, National Astronomical Observatories, Chinese Academy of Sciences, Beijing, China}
\affiliation{School of Astronomy and Space Science, University of Chinese Academy of Sciences, Beijing, China}

\author{Feng Chen}
\affiliation{School of Astronomy and Space Science, Nanjing University, Nanjing, China}
\affiliation{Key Laboratory of Modern Astronomy and Astrophysics (Nanjing University), Ministry of Education, Nanjing, China}

\author{Jinliang Wang}
\affiliation{State Key Laboratory of Solar Activity and Space Weather, National Astronomical Observatories, Chinese Academy of Sciences, Beijing, China}

\author{Yuliang Shen}
\affiliation{State Key Laboratory of Solar Activity and Space Weather, National Astronomical Observatories, Chinese Academy of Sciences, Beijing, China}

\author{Hao Li}
\affiliation{State Key Laboratory of Solar Activity and Space Weather, National Space Science Center, Chinese Academy of Sciences, Beijing, China}

\author{Yuanyong Deng}
\affiliation{State Key Laboratory of Solar Activity and Space Weather, National Astronomical Observatories, Chinese Academy of Sciences, Beijing, China}
\affiliation{School of Astronomy and Space Science, University of Chinese Academy of Sciences, Beijing, China}

\correspondingauthor{Yuanyong Deng; Wenxian Li}
\email{dyy@nao.cas.cn; wxli@nao.cas.cn}

\begin{abstract}
{

This work studied the diagnostic potential of the Mg\,\textsc{i} 12.32 $\mathrm{\mu}$m line for inferring various atmospheric physical parameters, including temperature, magnetic field, and {line-of-sight (LOS)} velocity, in the sunspot penumbra. 
We employed the STockholm inversion Code (STiC) to synthesize and invert the Stokes profiles of the Mg\,\textsc{i} 12.32 $\mathrm{\mu}$m line based on a sunspot atmospheric model simulated with the MURaM three-dimensional radiation magnetohydrodynamic code, and investigated the effects of limited spatial resolution and noise on the inversion results.
Our analysis demonstrates that the accuracy of retrieved atmospheric parameters is optimal for temperature at $\rm{log}\, \tau_{500}=-1.1$, and for magnetic field and LOS velocity at $\rm{log}\, \tau_{500}=-3.15$, where $\tau_{500}$ is the continuum optical depth at 500 nm. We further applied the inversion technique to real observations of the Mg\,\textsc{i} 12.32 $\mathrm{\mu}$m line obtained by the Accurate Infrared Magnetic Field Measurements of the Sun (AIMS) Telescope, deriving the magnetic field strength of a sunspot region. Our study reveals the diagnostic capability of the Mg\,\textsc{i} 12.32 $\mathrm{\mu}$m line for probing various atmospheric physical parameters in sunspot penumbrae under different conditions. These results provide practical guidance for the interpretation of AIMS observations and highlight the need for future facilities capable of higher spatial resolution and signal-to-noise ratios.
}
\end{abstract}


\section{Introduction} \label{sec:intro}

The magnetic field is a crucial physical parameter governing virtually all solar phenomena and activities \citep[e.g.][]{2006RPPh...69..563S,2014A&ARv..22...78W,2020Sci...369..694Y}. The Zeeman effect provides the primary mechanism for the magnetic field measurements, with the Zeeman splitting being proportional to
$g\lambda^2$, where $g$ is the effective Land\'{e} g-factor and $\lambda$ the central wavelength of the spectral lines. 
For spectral lines with clear Zeeman splitting, the magnetic field can be measured directly from the separation of the Zeeman components \citep{2004ASSL..307.....L}. 
Longer-wavelength spectral lines therefore offer distinct advantages in magnetic field measurements; among these, the Mg\,\textsc{i} 12.32 $\mathrm{\mu}$m line is the most sensitive magnetic probe and holds considerable promise for solar magnetic field measurements \citep{1983ApJ...269L..61B,1992A&A...253..567C,2014LRSP...11....2P}.

The 12.32 $\mathrm{\mu}$m line was first observed by \cite{1981ApJ...247L..97M} and later identified by \cite{1983ApJ...275L..11C} as a transition between high Rydberg states of Mg\,\textsc{i}. 
The emission feature is a consequence of population departures of the upper and lower levels caused by the non-local thermodynamic equilibrium (NLTE) process \citep{1992A&A...253..567C}.
The McMath-Pierce Telescope \citep{1964ApOpt...3.1337P} provided the majority of the Mg\,\textsc{i} 12.32 $\mathrm{\mu}$m line observations before its retirement in 2017. Based on these observations, the Mg\,\textsc{i} 12.32 $\mathrm{\mu}$m line has been employed for magnetic field measurements in various solar features. \citet{1989ApJ...340..571Z} measured the magnetic field in plages and sunspots.
\citet{1993ApJS...86..313H} derived the horizontal distribution of parameters such as magnetic field strength, inclination, azimuth, and magnetic field filling factors of two sunspots from the polarimetric observations of the Mg\,\textsc{i} 12.32 $\mathrm{\mu}$m line.
\citet{2007SoPh..241..213M} constructed solar vector magnetogram of a sunspot by applying the nonlinear least-squares fits of the Seares formula \citep{1913ApJ....38...99S} to the observed Stokes profiles of the Mg\,\textsc{i} 12.32 $\mathrm{\mu}$m line.

Recently, the Accurate Infrared Magnetic Field Measurements of the Sun (AIMS) Telescope has been completed \citep{2025RAA....25g5020D}. The primary scientific instrument of AIMS is the Fourier Transform Infrared Spectrograph (FTIR), which acquires Stokes profiles of the Mg\, \textsc{i} 12.32 $\mathrm{\mu}$m line for the purpose of precise measurements of solar magnetic fields. To better facilitate scientific research based on AIMS observations, the group have conducted a series of studies on the formation mechanism and magnetic field measurement potential of this spectral line. \citet{2020ApJ...898..134H} performed NLTE calculations for the Mg\,\textsc{i} 12.32 $\mathrm{\mu}$m line under one-dimensional flare atmosphere models. To investigate magnetic field measurement methods when Zeeman splitting is not clearly separated under relatively weak magnetic fields, \citet{2021A&A...646A..79L} derived magnetic field calibration curves based on one-dimensional solar atmospheric models by integrating the Stokes profiles. They found that the wavelength-integrated method is a very useful tool for calibrating the longitudinal magnetic field ($B_l$) weaker than 300 \wyc{G} and the horizontal magnetic field ($B_h$) weaker than 500 \wyc{G}. \citet{2024A&A...686A.278S} investigated the applicability and limitations of the weak field approximation for this mid-infrared spectral line based on a three-dimensional magnetohydrodynamic (3D MHD) simulation model for an enhanced network computed using the Bifrost code, and reported that the weak field approximation is suitable for magnetic field measurements when $B_l<150\ \rm{G}$. More recently, \citet{2025A&A...703A..48W} studied the characterization and formation mechanism of the Mg\,\textsc{i} 12.32 $\mathrm{\mu}$m line in the quiet Sun and sunspot based on a 3D MHD model.
\citet{Deng2026} identified an apparent magnetic field weakening in flare impulsive phase from Mg\,\textsc{i} 12.32 $\mathrm{\mu}$m observations.

Despite the unique advantage of this mid-infrared line in measuring magnetic fields via Zeeman splitting, obtaining accurate vector magnetic fields and their height-dependent information, as well as simultaneously retrieving other atmospheric physical parameters such as temperature and velocity, requires inversion techniques. Inversions aim to search for an atmospheric model that best fits the observed Stokes profiles. Typically, inversion codes incorporate a synthesis module to generate synthetic Stokes profiles and an algorithm that adjusts the model atmosphere to improve the fit to the observed profiles \citep{2016LRSP...13....4D}. Inversion techniques have been widely employed in the measurement of solar atmospheric physical parameters for various spectral lines \citep[e.g.,][]{2019A&A...627A.101V,2020A&A...644A..43P,2023FrASS..1033429S}.
\citet{2025A&A...701A.188S} synthesized Stokes profiles of the Mg\,\textsc{i} 12.32 $\mathrm{\mu}$m line based on a 3D MHD model of an enhanced network and used the STockholm inversion Code \citep[STiC,][]{2016ApJ...830L..30D, 2019A&A...623A..74D} to invert atmospheric parameters, in order to investigate the diagnostic capability of this line to infer the magnetic fields. However, \citet{2025A&A...701A.188S} focused on weak magnetic fields, i.e., when the magnetic field strength is less than 500 \wyc{G}. For strong magnetic fields, such as those in sunspot penumbrae, the diagnostic capability of this mid-infrared spectral line for the solar atmosphere has not yet been studied.

In this work, we employed the STiC code to synthesize Mg\,\textsc{i} 12.32 $\mathrm{\mu}$m Stokes profiles for a 3D sunspot atmospheric model, and then inverted Stokes profiles and compared to the original simulation atmosphere. We also investigated the influence of noise and limited spatial resolution on the inversion results. 
In Section 2, we describe the atmospheric model and the settings of the inversion code used in this study. In Section 3, we present the synthesis and inversion results and apply the method to real AIMS observational data. The conclusions are given in Section 4.

\begin{figure}[ht!]
\centering
\includegraphics[width=12.5cm]{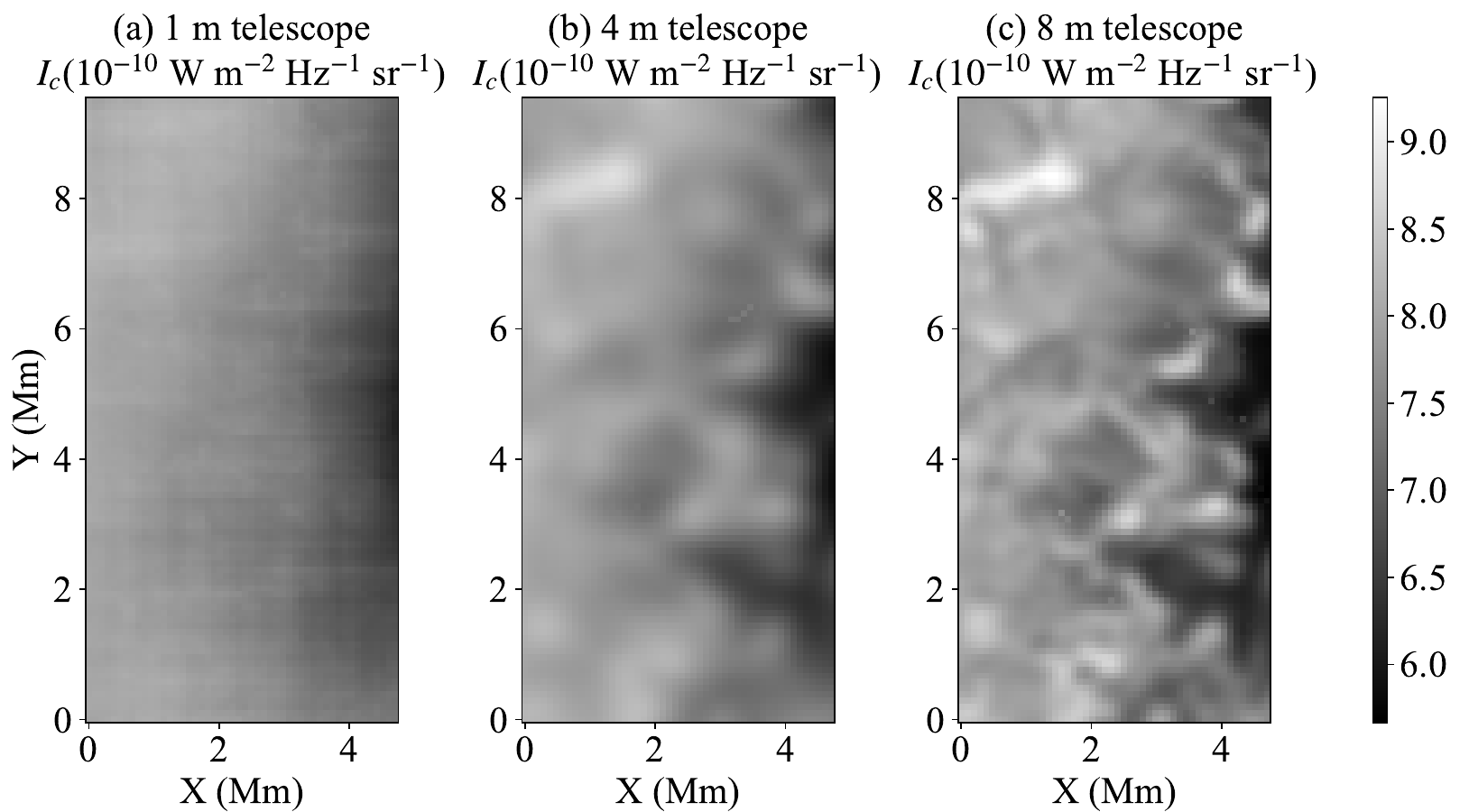}
\caption{ 
Synthetic continuum intensity $I_c$ maps for 1 m, 4 m, 8 m telescope, from left to right.
}
\label{fig1}
\end{figure}

\begin{figure}[ht!]
\centering
\includegraphics[width=\hsize]{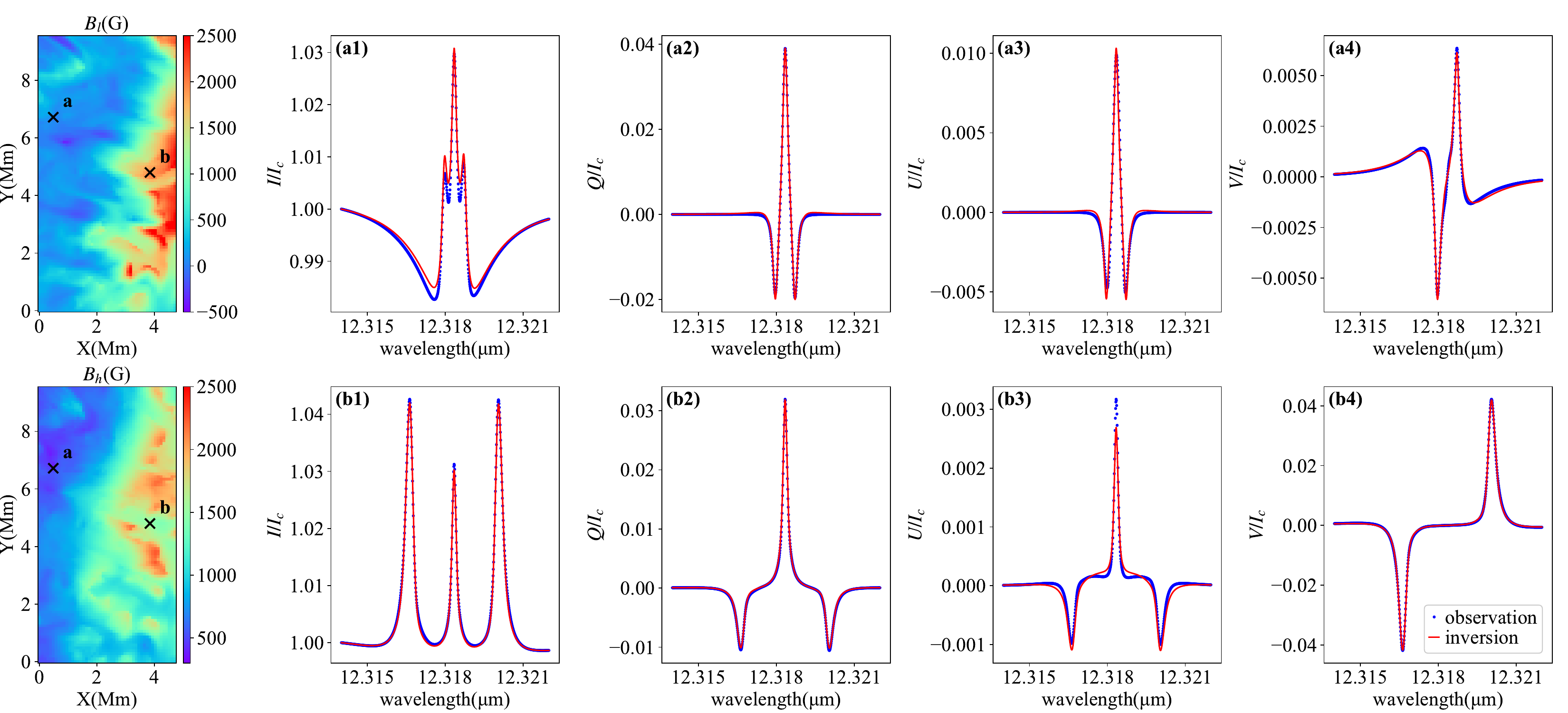}
\caption{
First column: the distribution maps of longitudinal and horizontal magnetic field $B_{l}$ and $B_{h}$ at $\rm{log}\, \tau_{500}=-3.15$. The black crosses marked with a and b indicate the pixels whose Stokes profiles at a spatial resolution of an 8 m telescope are shown in panels (a1)$\sim$(a4) and (b1)$\sim$(b4), respectively. Panels (a1)$\sim$(a4) and (b1)$\sim$(a4) show the synthesized (blue) and their corresponding fitted (red) Stokes profiles for the two selected pixels a and b, respectively.
}
\label{fig2}
\end{figure}

\begin{figure}[ht!]
\centering
\includegraphics[width=\hsize]{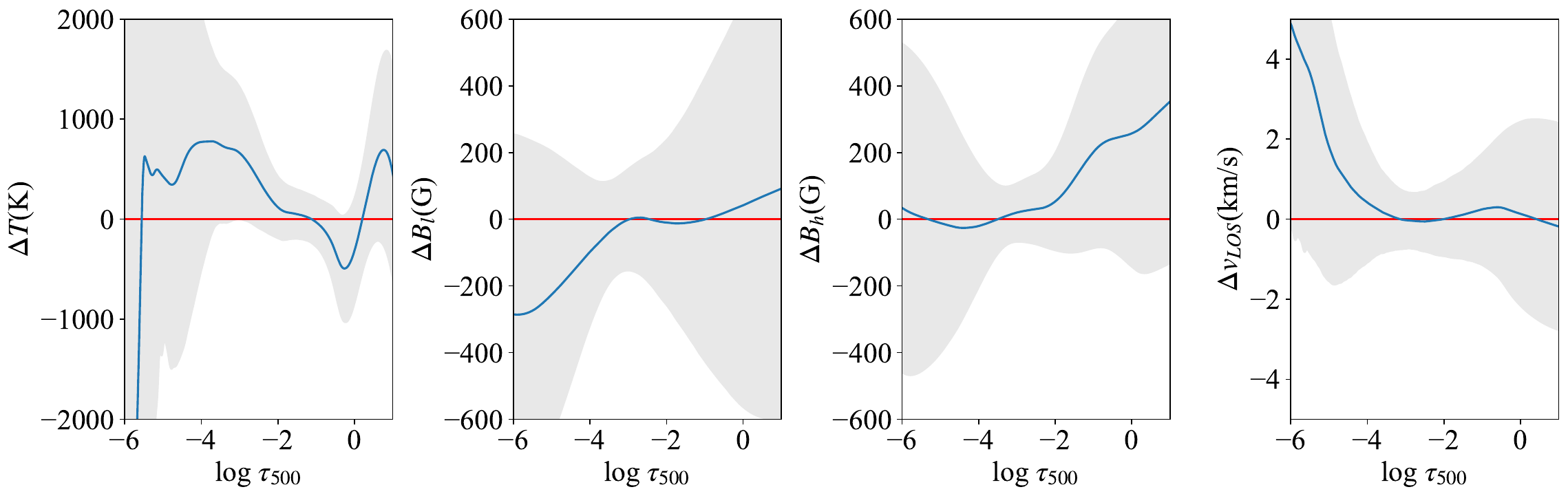}
\caption{ 
Mean differences between the inferred atmospheric physical parameters from the Stokes profiles with spatial resolution of 8 m telescope, and the physical parameters in the model atmosphere, indicated by the blue lines. {The gray shaded region encloses} the standard deviation of the differences. The red lines represent the reference lines for zero. From left to right: temperature, longitudinal and horizontal magnetic field, LOS velocity.
}
\label{fig3}
\end{figure}

\section{Models and Methods}

In this study, we used the same MURaM snapshot \citep{2005A&A...429..335V,2017ApJ...834...10R} as used in our previous work  (\cite{2025A&A...703A..48W}, hereafter referred to as Paper I).
We selected the sunspot penumbra region extending from 65.76 to 70.56 Mm in the X direction and from 19.2 to 28.8 Mm in the Y direction in Figure 1 of Paper I, corresponding to a horizontal extension of 4.8$\times$9.6 $\rm{Mm}^2$, or 50$\times$100 in terms of grid points. 
According to the results presented in Paper I, this region exhibits strong magnetic fields and prominent Mg\,{\sc i} 12.32 $\mu$m line emission feature, making it well suited for the present study, which aims to investigate the inversion capability of the Mg\,{\sc i} 12.32 $\mu$m line to retrieve strong magnetic fields and other physical parameters.
For the atomic model, we adopted the \texttt{MgI\_66.atom} model in the RH package, adapted from \citet{1992A&A...253..567C}. This model comprises 66 levels, including 65 Mg\,{\sc i} energy levels and one ground level of Mg\,{\sc ii}, with a total of 315 line transitions. The energy levels have been updated according to the NIST Atomic Spectra Database \citep{NIST_ASD}. 

We used the STiC code \citep{2016ApJ...830L..30D, 2019A&A...623A..74D} to synthesize and invert atmospheric physical parameters. The synthesis module of STiC utilizes a modified version of the RH code \citep{2001ApJ...557..389U} to solve the NLTE radiative transfer problem, while the inversion module adopts the Levenberg-Marquardt algorithm to adjust the model atmosphere to improve the fit to the observed profiles. STiC also incorporates the equation of state extracted from the Spectroscopy Made Easy code \citep{2017A&A...597A..16P}. 

The inversions were performed within a model atmosphere comprising equally spaced layers between $\rm{log}\, \tau_{500}=-6$ and $1$, where $\tau_{500}$ is the continuum optical depth at $\lambda=500$ nm. 
{Since no widely accepted atmospheric model capable of characterizing the thermodynamic and magnetic complexity of penumbral structures is currently available, we adopted the FAL-C model \citep{1993ApJ...406..319F} as the initial atmospheric model. The FAL‑C model represents a standard average quiet‑Sun temperature–pressure stratification, and has been widely adopted as the default initial atmosphere for NLTE inversions of sunspot regions \citep[e.g.,][]{2016ApJ...830L..30D,2025A&A...699A.121K,2026ApJ..1009L..37T}. Serving as a physically reasonable and numerically stable initial condition, the FAL-C model allows the inversion code to effectively adjust the stratification of physical parameters at each node to fit the observed Stokes profiles. To investigate the sensitivity of the inversion results to the initial atmospheric model, we selected a small representative penumbral region and performed tests using both the FAL-C model and the original MHD model atmosphere as initial models. The test results indicate that both schemes yield consistent inversion parameters. We therefore conclude that the inversion results are insensitive to the choice of the initial atmospheric model, and adopting FAL-C as the initial model is reasonable.}

The initial magnetic field was calculated using the Seares formula and assumed to be uniformly distributed  \citep{1913ApJ....38...99S,1993ApJS...86..313H,2007SoPh..241..213M}.
The number of nodes used in the inversions was set as follows: 6 for temperature $T$, 1 for turbulence velocity $v_{turb}$, 3 for {line-of-sight (LOS)} velocity $v_{LOS}$, longitudinal magnetic field $B_{l}$ and horizontal magnetic field $B_{h}$, and 1 for azimuth $\chi$. 
{These nodes were uniformly distributed in the range $\log \tau_{500}=-6$ in $[-6,1]$. Cubic Bezier functions were employed for interpolation between the nodes.}
Since a small number of nodes was used here, oscillatory behavior in the solution is usually rare; consequently, we did not need to use regularization terms in the inversions.
Equal weights were assigned to all wavelength points within each Stokes profile, with a relative weight ratio of $I:Q:U:V = 1:5:5:5$. A single inversion cycle was performed.

\begin{figure}[ht!]
\centering
\includegraphics[width=\hsize]{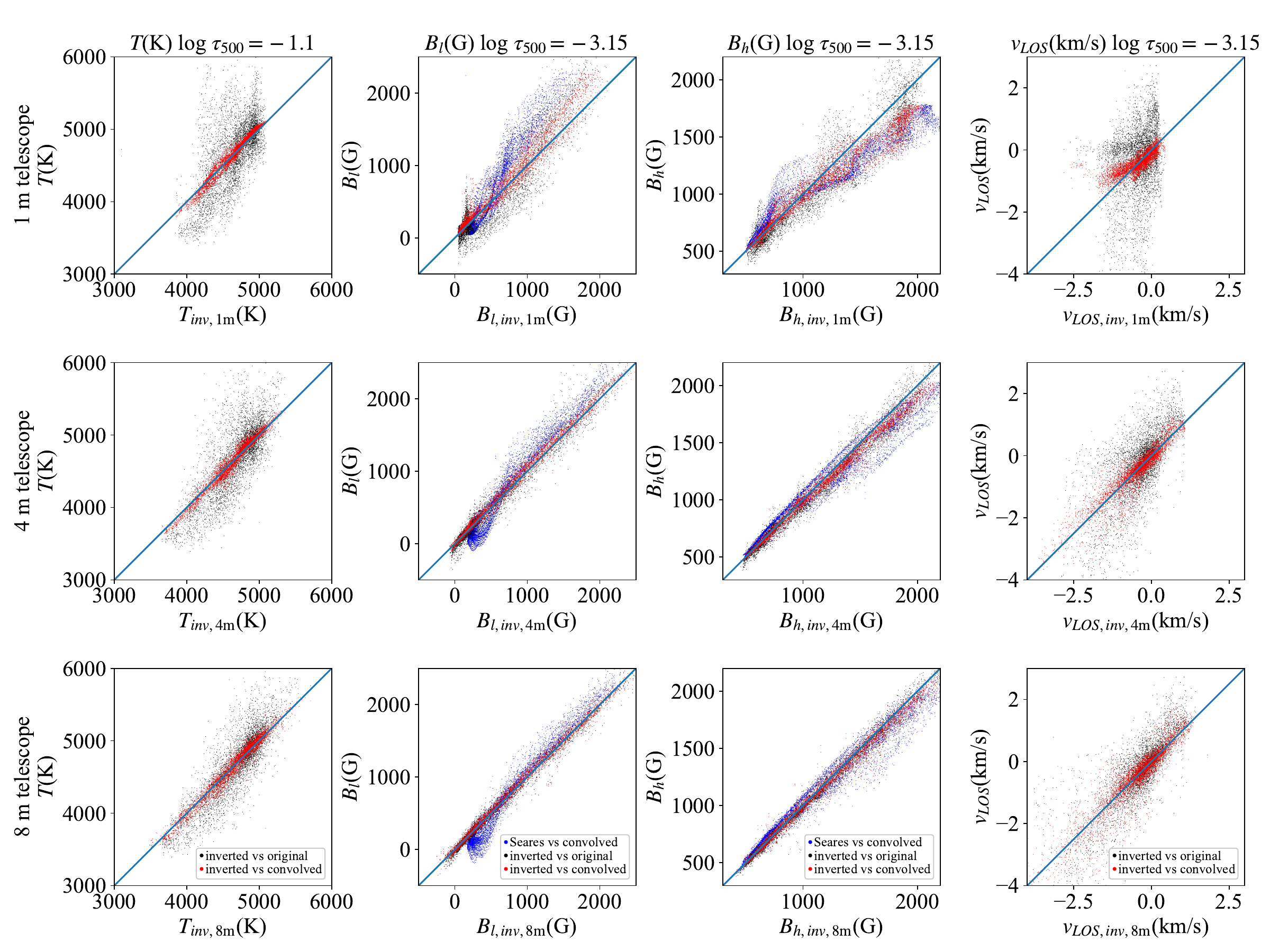}
\caption{ 
Scatter plots of inverted, original, convolved physical parameters and magnetic field obtained from Seares formula. From left to right: temperature at $\rm{log}\, \tau_{500}=-1.1$, longitudinal magnetic field at $\rm{log}\, \tau_{500}=-3.15$, horizontal magnetic field at $\rm{log}\, \tau_{500}=-3.15$, LOS velocity at $\rm{log}\, \tau_{500}=-3.15$. From top to bottom: inverted, original and convolved physical parameters corresponding to 1-meter, 4-meter, 8-meter telescope, where $\tau_{500}$ is the continuum optical depth at $\lambda=500$ nm. Black dots are comparison of inverted and original physical parameters, {red dots} are comparison of inverted and physical parameters convolved with respective PSF, and blue dots are comparison of magnetic fields obtained from Seares formula and those convolved with respective PSF. {The horizontal axes show the inverted physical parameters, or those derived from the Seares formula (for magnetic field strength only). The vertical axes show the reference physical parameters, the original one from the MHD model, or the PSF-convolved MHD parameters. Black dots in each panel: Comparison between the inverted parameters and the original MHD atmospheric parameters. Red dots in each panel: Comparison between the inverted parameters and the PSF-convolved MHD atmospheric parameters. Blue dots in columns 2 and 3: Comparison between the magnetic field strength derived from the Seares formula and the PSF-convolved magnetic field.}
}
\label{fig4}
\end{figure}

\section{Results and discussions}

\subsection{Inversion of profiles with limited spatial resolution}

Due to the limitation of telescope aperture, we can only obtain observed profiles with limited spatial resolution. To investigate the effect of spatial resolution on inversions, we followed the approach of \citet{2024A&A...686A.278S} and generated observed profiles corresponding to 1-meter, 4-meter, and 8-meter telescopes, which represent the existing largest mid-infrared solar telescope AIMS \citep{2025RAA....25g5020D}, the largest solar telescope Daniel K. Inouye Solar Telescope (DKIST) \citep{2020SoPh..295..172R}, and the proposed Chinese Giant Solar Telescope (CGST) \citep{2012SPIE.8444E..05L}, respectively. 
The Stokes profiles with limited spatial resolution were obtained by convolving the original synthetic Stokes profiles with Gaussian functions to simulate the point spread function (PSF) of the telescope. The spatial resolution, i.e., the full width at half maximum (FWHM) of the convolved Gaussian function, was calculated according to the Rayleigh criterion $\rm{FWHM}=1.22\lambda/D$, where $\lambda$ is the wavelength of the Mg\,\textsc{i} 12.32 $\mathrm{\mu}$m line and $D$ is the telescope aperture. 
The spatial resolutions for 1-meter, 4-meter, and 8-meter telescopes are  $3.1^{''}$, $0.78^{''}$, $0.39^{''}$, respectively. Subsequently, we performed inversion on the convolved Stokes profiles using the settings described in Section 2. 
Figure~\ref{fig1} shows the synthetic continuum intensity $I_c$ maps for 1 m, 4 m, and 8 m telescopes. With increasing telescope aperture, the spatial resolution is correspondingly enhanced, allowing more small-scale structures on the solar disk to be observed.
Two examples of inverted Stokes profiles for representative pixels are presented in {Figure}~\ref{fig2}. The locations of these two pixels, denoted as a and b, are marked in the longitudinal ($B_l$) and horizontal ($B_h$) magnetic field maps shown in the left panels of {Figure}~\ref{fig2}. Pixel a is located in a region with a relatively weak magnetic field, whereas pixel b corresponds to an area characterized by stronger longitudinal and horizontal magnetic fields. The synthetic Stokes profiles ($I/I_c$, $Q/I_c$, $U/I_c$, and $V/I_c$, where $I_c$ represents the continuum intensity) at the spatial resolution of an 8 m telescope, together with the corresponding inverted profiles, are displayed in the right-hand panels. The fits satisfactorily reproduce the features of the synthetic Stokes profiles, including the absorption trough in Stokes $I$ and the complex Stokes $V$ profile observed in pixel a.

\begin{figure}[ht!]
\centering
\includegraphics[width=\hsize]{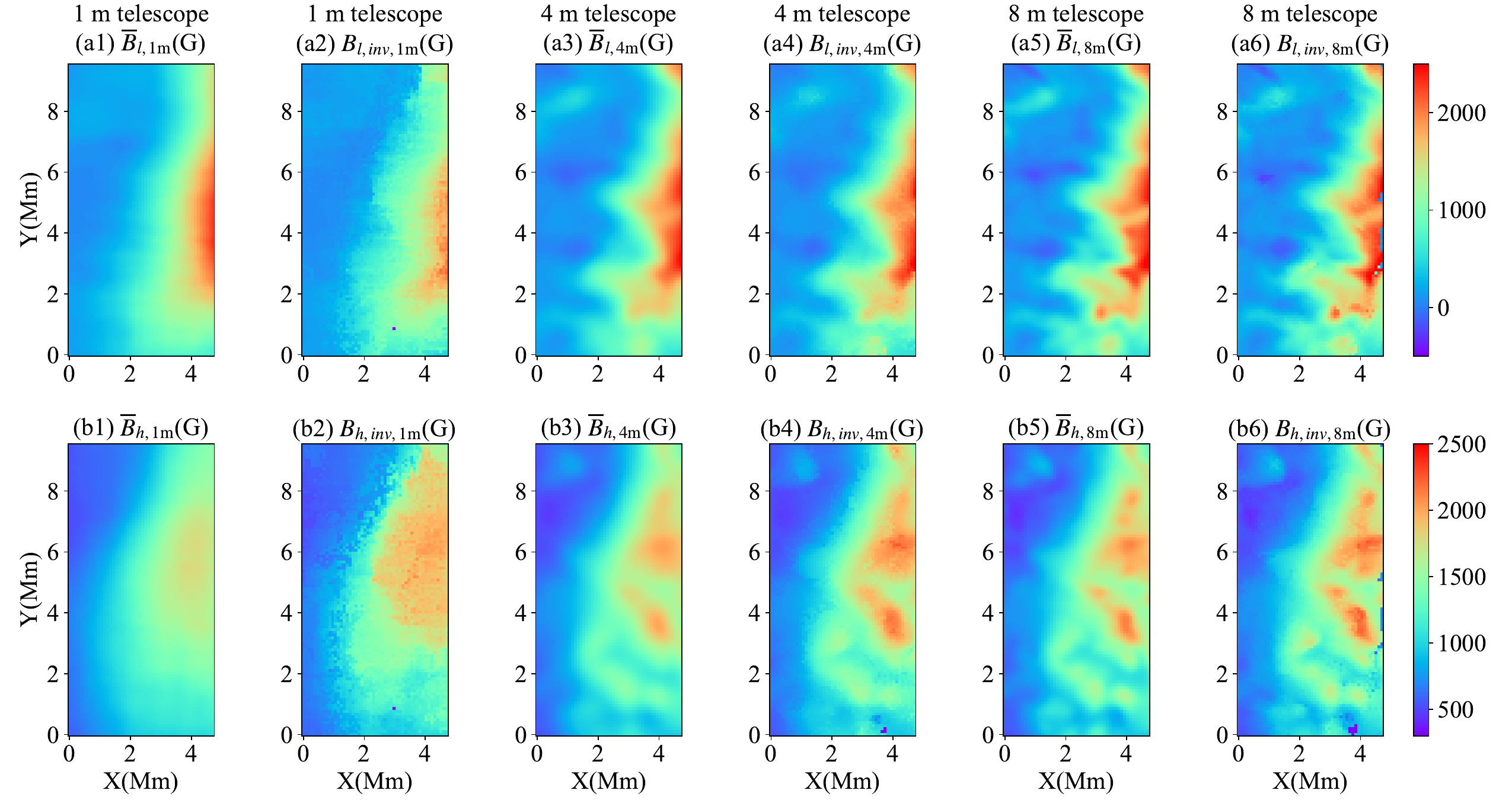}
\caption{ 
Distribution maps of longitudinal and horizontal magnetic field at $\rm{log}\, \tau_{500}=-3.15$. Panels (a1), (a3), (a5): longitudinal magnetic field convolved with PSFs of 1-meter, 4-meter, 8-meter telescope; panels (a2), (a4), (a6): longitudinal magnetic field inverted from the Stokes profiles with spatial resolution of 1-meter, 4-meter, 8-meter telescope. Panels (b1)$\sim$(b6): same as panels (a1)$\sim$(a6), but for horizontal magnetic field. 
}
\label{fig5}
\end{figure}

\begin{figure}[ht!]
\centering
\includegraphics[width=\hsize]{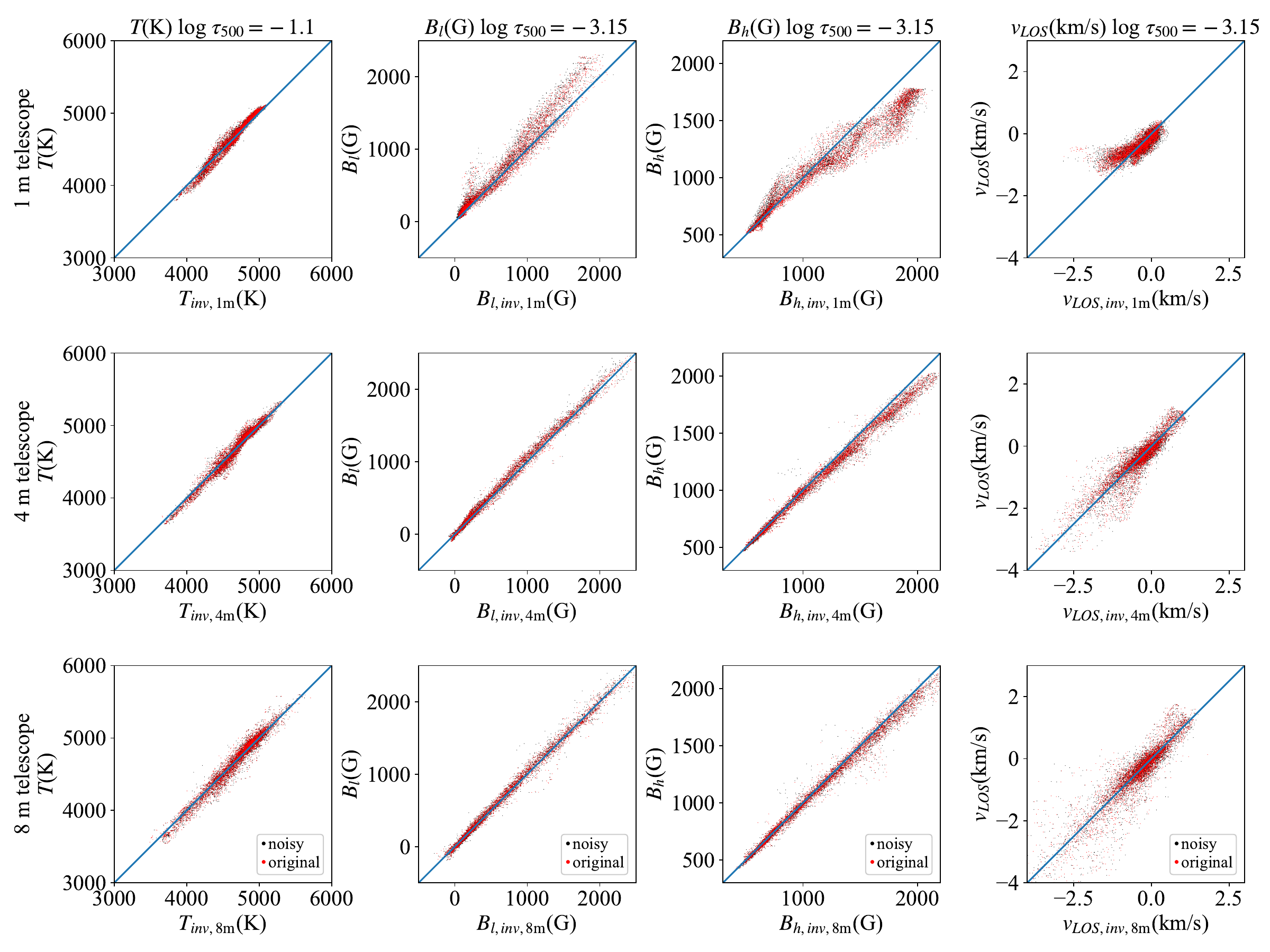}
\caption{ 
Similar to Figure~\ref{fig4}, but for comparison between inverted and physical parameters convolved with respective PSF. Black dots are inversion results of the Stokes profiles with limited spatial resolution under the noise level of $5\times 10^{-3}I_c$, and red dots are inversion results of the Stokes profiles with limited spatial resolution without noise. The horizontal axes represent the inverted physical parameters, and the vertical axes represent the PSF-convolved physical parameters in the MHD model.
}
\label{fig6}
\end{figure}

\begin{figure}[ht!]
\centering
\includegraphics[width=\hsize]{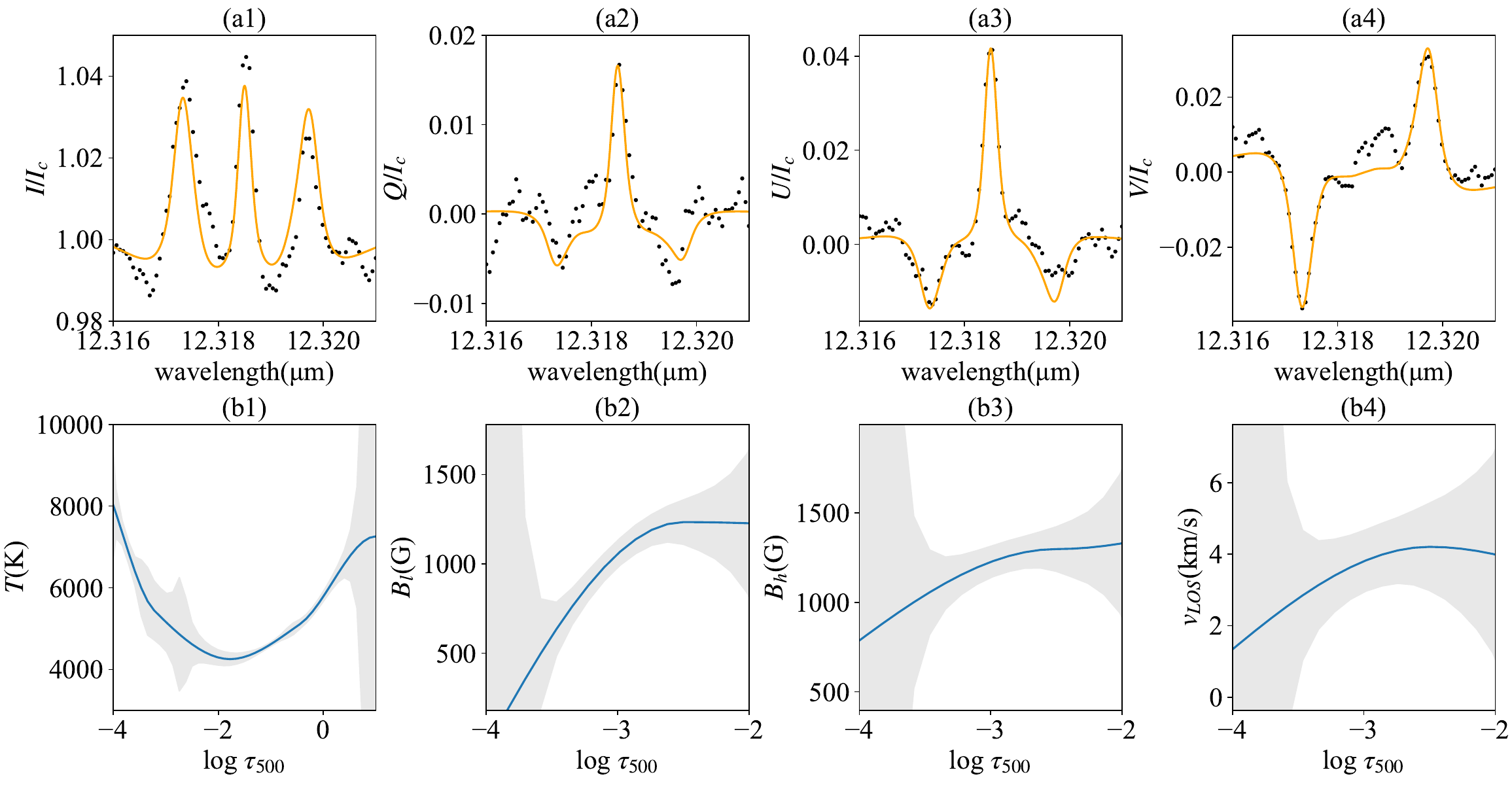}
\caption{ 
AIMS observations and inversion results. Top panels (a1)$\sim$(a4): observed (black dots) and inverted synthetic (orange) normalized Stokes profiles. Bottom panels (b1)$\sim$(b4): inversion results of temperature, longitudinal and horizontal magnetic field, and LOS velocity; blue lines mark best-fit solutions, gray shading indicates inversion uncertainties.
}
\label{fig8}
\end{figure}

To evaluate the diagnostic capability of the Mg\,\textsc{i} 12.32 $\mathrm{\mu}$m line for different physical parameters, we took the inversion results of the convolved profiles for the 8-meter telescope as an example and calculated the mean (solid blue line) and standard deviation (shaded region) of the differences between the inferred atmospheric parameters and the original atmospheric parameters. 
The results are shown in {Figure}~\ref{fig3}. 
{As can be seen from Figure~\ref{fig3}, the standard deviation remains small for temperature in the height range of $\rm{log}\, \tau_{500}=[-3,0]$. The standard deviation reaches its minimum at $\rm{log}\, \tau_{500}=-1.1$, and meanwhile the mean difference is close to 0, indicating the optimal diagnostic capability for temperature at this height.
For the magnetic field and LOS velocity, the standard deviation is relatively small in the height range of $\rm{log}\, \tau_{500}=[-4,-2]$. The standard deviation reaches its minimum at $\rm{log}\, \tau_{500}=-3.15$, and meanwhile the mean difference is close to 0. }
This conclusion is consistent with the response function calculations in previous work \citep{2021A&A...646A..79L,2025A&A...703A..48W}, where the maximum response function for the magnetic field appears at a higher height than that for temperature.

When accounting for the degradation of spatial resolution, the observed spectral profile at a given pixel is obtained by convolving the intrinsic profiles with the telescope PSF. This means the observed spectrum is actually a weighted average of contributions from neighboring pixels, with the largest weight at the central position and decreasing weights toward the edges. As a result, the inferred parameters from such a convolved spectrum represent an effective atmosphere that reflects the weighted contribution of multiple pixels rather than the intrinsic local atmosphere at a single pixel. To assess the inversion performance under degraded resolution, we therefore compare the inverted results with two reference parameters: (i) the original parameters of the MHD model at each pixel, which tests the intrinsic recovery capability of the inversion; and (ii) the PSF convolved physical parameters, i.e., the spatial weighted average of the atmospheric quantities computed using the same PSF. The latter comparison tests whether the inversion correctly recovers the effective atmosphere actually encoded in the observed spectrum. Both comparisons are physically meaningful and complementary.
Figure~\ref{fig4} shows scatter plots comparing the inferred atmospheric parameters with the MHD values for all 5,000 pixels at different spatial resolutions. The parameters shown are temperature at $\log \tau_{500} = -1.1$, longitudinal and horizontal magnetic fields, and LOS velocity at $\log \tau_{500} = -3.15$. 
To evaluate the physical meaning of the inferred physical parameters, we compared them with both the original atmospheric parameters in the model (black dots) and the parameters convolved with the respective PSF (red dots). For the magnetic field, we also compared with the results calculated according to the Seares formula. 
Figure~\ref{fig5} shows the two-dimensional distribution maps of the inverted, original, and PSF-convolved longitudinal and horizontal magnetic fields at $\rm{log}\, \tau_{500}=-3.15$.
As expected, the agreement between the inferred physical parameters and the original model parameters improves with higher spatial resolution, and the agreement between the inferred physical parameters and the PSF-convolved parameters is better, especially for temperature. 
The longitudinal magnetic field strength obtained from the Seares formula shows large deviations from the model values at the weak-field end, which is caused by the weak $\pi$ component at weak longitudinal fields, making the Seares formula unable to fit the profiles well. The inversions significantly improve the accuracy of magnetic field measurements compared with the Seares values. 
In addition, spatial resolution has a greater impact on the inversion results for the magnetic field than the temperature. At the resolution of the 1-meter telescope, the inferred magnetic fields differ considerably from the model values, while the differences are relatively smaller bwtween the 4-meter and 8-meter apertures. 
Overall, higher spatial resolution leads to more reliable constraints on the penumbral model atmosphere retrieved from the Mg\,\textsc{i} 12.32\,$\mathrm{\mu}$m line, particularly for the magnetic field.

\subsection{Inversion of noisy profiles with limited spatial resolution}

\citet{2024A&A...686A.278S} investigated the influence of four different noise levels on the inferred atmospheric parameters and found that the accuracy of inverted parameters only degrades significantly at relatively high noise levels, such as above $1\times 10^{-3}I_c$. 
Therefore, we added a noise level of $5\times 10^{-3}I_c$ to the Mg\,\textsc{i} 12.32 $\mathrm{\mu}$m Stokes profiles described in Section 3.1, and then performed inversions on the noisy profiles with limited spatial resolution to evaluate the effect of photon noise on the inversion results. 
Figure~\ref{fig6} shows scatter plots comparing the physical parameters obtained from the inversion of noisy Stokes profiles with those PSF-convolved model atmospheric values. 
We calculate the standard deviation of the differences between inferred and convolved physical parameters, and the results are shown in Table \ref{table1}. For the three different spatial resolutions, a noise level of $5\times 10^{-3}I_c$ does not significantly influence the standard deviation of inversion errors.
Consequently, the inversion results shown in {Figure}~\ref{fig6} are similar to those in {Figure}~\ref{fig4}, indicating that at the noise level of $5\times 10^{-3}I_c$, the noise does not significantly affect the inferred results, and the inversion accuracy is mainly influenced by the spatial resolution.

\begin{deluxetable*}{ccccc}
\tablenum{1}
\label{table1}
\tablecaption{Standard deviation of the differences between inferred and convolved physical parameters}
\tablewidth{0pt}
\tablehead{
\colhead{} & \colhead{$\sigma_T$(K)} & \colhead{$\sigma_{B_{l}}$(G)} & \colhead{$\sigma_{B_{h}}$(G)} & \colhead{$\sigma_{v_{LOS}}$(\kms)}
}
\startdata
1 m telescope (original) & 55 & 142 & 136 & 0.29 \\
1 m telescope (noisy) & 56 & 122 & 140 & 0.31 \\
4 m telescope (original) & 62 & 50 & 54 & 0.30 \\
4 m telescope (noisy) & 62 & 52 & 57 & 0.31 \\
8 m telescope (original) & 73 & 50 & 49 & 0.42 \\
8 m telescope (noisy) & 74 & 54 & 52 & 0.42 \\
\enddata
%\tablecomments{}
\end{deluxetable*}

\subsection{Inversion of AIMS observations}

We further applied the above inversion strategy to real AIMS observational data. The target was NOAA Active Region 13647, observed on April 22nd, 2024. We selected one pixel from penumbral region as example. 
The observed Stokes profiles, fitted profiles, and the inversion results for temperature, longitudinal magnetic field, horizontal magnetic field, and LOS velocity are shown in {Figure}~\ref{fig8}. 
The intensity calibration was performed using quiet Sun observations from AIMS, with the continuum intensity $I_c$ scaled to the continuum intensity of the {FAL-C model} synthesized by STiC. 
The inversion settings were the same as those described in Section 2. In addition, we evaluated the uncertainty $\sigma_m$ of the inferred physical parameters, which was calculated according to the following formula \citep{2003isp..book.....D}:
\begin{equation}
\label{eq1}
\sigma_m^2 \simeq \frac{2}{np+r}\frac{\sum\limits_{s=0}^3 \sum\limits_{i=1}^q [I_s^{obs}(\lambda_i)-I_s^{syn}(\lambda_i;\bm{x})]^2 w_{s,i}^2}{\sum\limits_{s=0}^3 \sum\limits_{i=1}^q R_{m,s}^2(\lambda_i) w_{s,i}^2},
\end{equation}
where $m$ denotes the atmospheric parameter,  $s$ denotes the Stokes parameter, $n$ is the number of optical depth grid points, $p$ is the number of atmospheric parameters varying with depth, $r$ is the number of atmospheric parameters which are constant, $I_s^{obs}$, $I_s^{syn}$ are the observed and inverted Stokes profiles, $w_{s,i}$ are the weights for wavelength points, and $R_{m,s}$ are the response functions.

As can be seen from {Figure}~\ref{fig8}, the temperature uncertainty is relatively small over a wide height range, i.e., $\rm{log}\, \tau_{500}=[-4,0]$, while the uncertainties in the inferred magnetic field and LOS velocity are relative small at $\rm{log}\, \tau_{500}=-3.15$. This is consistent with the conclusion from {Figure}~\ref{fig3}. 
The longitudinal and horizontal magnetic field and LOS velocity of the selected pixel at $\rm{log}\, \tau_{500}=-3.15$ are 938 \wyc{G}, 1179 \wyc{G}, and 3.6 \kms, respectively.
It should be noted that the uncertainties are relatively large at other heights, indicating that single-line inversions cannot provide accurate physical parameters over the full height range, and that joint inversions with multiple lines are required.
A detailed analysis of this observational event is currently underway.

\section{Conclusions}

In this work, we performed NLTE inversions of the Mg\,\textsc{i} 12.32 $\mathrm{\mu}$m line in the sunspot penumbra using a 3D MHD simulation of a sunspot penumbra. 
We first used the STiC code to synthesize the full Stokes profiles based on the penumbral model atmosphere produced by MURaM. 
We then added the effects of limited spatial resolution and noise level to the profiles, and performed NLTE inversions using STiC code. 
By comparing the inferred atmospheric parameters with those in the model atmosphere, we evaluated the capability of the Mg\,\textsc{i} 12.32 $\mathrm{\mu}$m line to infer physical parameters in the penumbra. 
Finally, we conducted an inversion test on the observed polarization data from AIMS.

According to our findings, the differences between the inferred physical parameters and the original parameters in the model atmosphere reach their minimum at $\rm{log}\, \tau_{500}=-1.1$ for the temperature, and at $\rm{log}\, \tau_{500}=-3.15$ for the magnetic field and the LOS velocity. 
Higher spatial resolution enables more detailed and accurate recovery of the solar atmospheric parameters. 
We also tested the impact of noise on the inversion results by adding noise to the synthetic Stokes profiles; the inferred magnetic field vector and thermodynamic parameters show no significant change for noise levels up to $5\times 10^{-3}I_c$. 
The inversion application on AIMS observational data verify the feasibility of the inversion strategy used in this paper and demonstrate the necessity of future multi-line joint inversion for inferring accurate atmospheric parameters at different heights.

This study helps us understand the diagnostic capability of the mid-infrared Mg\,\textsc{i} 12.32 $\mathrm{\mu}$m line for penumbral atmospheric parameters. The inversion strategy used in this work can be used to analyze future AIMS observational data and help us interpret the inversion results.

\section{Acknowledgments}
This work is supported by the National Natural Science Foundation of China grants 12373058, 11427901, 12422308 and 12373054, National Key R\&D Program of China 2022YFF0503803, the Specialized Research Fund for State Key Laboratory of Solar Activity and Space Weather and the Strategic Priority Research Program of the Chinese Academy of Sciences, grants No. XDB0560000. Deng is also Funded by the Xinjiang Talent Development Fund XJRC-2025-KJ-YJ-CXPT-179.

\bibliography{sample631}{}
\bibliographystyle{aasjournal}

\end{document}